\documentclass[
  aps,
  prd,
  reprint,
  superscriptaddress,
  nofootinbib,
  floatfix
]{revtex4-2}

\usepackage{amsmath,amssymb}
\usepackage{graphicx}
\usepackage{bm}
\usepackage{hyperref}
\hypersetup{hidelinks}
\usepackage{xcolor}
\usepackage[normalem]{ulem}

\begin{document}

\title{From Local Electron Spectra to Galactic Diffuse Gamma Rays: Uncertainty from Stochastic Sources}

\author{En-Sheng Chen}
\affiliation{
State Key Laboratory of Particle Astrophysics, Institute of High Energy
Physics, Chinese Academy of Sciences, Beijing 100049, China}
\affiliation{
TIANFU Cosmic Ray Research Center, Chengdu, Sichuan,  China}

\author{Xing-Jian Lv}
\affiliation{
State Key Laboratory of Particle Astrophysics, Institute of High Energy
Physics, Chinese Academy of Sciences, Beijing 100049, China}
\affiliation{
University of Chinese Academy of Sciences, Beijing 100049, China}

\author{Kun Fang}
\email{fangkun@ihep.ac.cn}
\affiliation{
State Key Laboratory of Particle Astrophysics, Institute of High Energy
Physics, Chinese Academy of Sciences, Beijing 100049, China}

\author{Peng-Fei Yin}
\affiliation{
State Key Laboratory of Particle Astrophysics, Institute of High Energy
Physics, Chinese Academy of Sciences, Beijing 100049, China}

\author{Xiao-Jun Bi}
\email{bixj@ihep.ac.cn}
\affiliation{
State Key Laboratory of Particle Astrophysics, Institute of High Energy
Physics, Chinese Academy of Sciences, Beijing 100049, China}
\affiliation{
University of Chinese Academy of Sciences, Beijing 100049, China}
\affiliation{
TIANFU Cosmic Ray Research Center, Chengdu, Sichuan,  China}


\begin{abstract}

The propagation distances of high energy cosmic-ray electrons are limited by radiative cooling, which makes the local high-energy electron spectrum sensitive to the injection history of nearby sources. Using three-dimensional, time-dependent GALPROP simulations with discrete, finite-lifetime sources, we investigate the fluctuations in the local electron spectrum. When the Galactic electron injection spectrum is calibrated using the measured local electron spectrum, source-history fluctuations introduce uncertainty into the inferred Galactic electron spectrum, which propagates into predictions of Galactic diffuse inverse-Compton (IC) emission.
For both the inner and outer Galactic-plane regions, the amplitude of this uncertainty in the diffuse IC emission is significant and can be larger than diffuse gamma-ray excess reported by LHAASO. This study highlights the importance of accounting for the stochasticity of electron sources when interpreting the Galactic diffuse gamma-ray emission.

\end{abstract}

\maketitle

\section{Introduction}
\label{sec:intro}

Galactic diffuse gamma-ray emission offers a probe of cosmic rays (CRs) 
and their interactions with the interstellar environment across the Milky Way. 
Hadronic CRs produce gamma rays through
neutral-pion decay following collisions with interstellar gas, while
electrons and positrons generate inverse-Compton (IC) emission by
scattering interstellar photons. Bremsstrahlung provides an additional
leptonic contribution, particularly at lower energies. 
The observed intensity thus depends on the spectra and 
spatial distributions of the CRs, the distributions of target gas and radiation.
Advances in gamma-ray astronomy have extended diffuse-emission measurements from GeV to PeV energies while improving their precision~\cite{Ackermann2012,PhysRevD.90.122007,ARGO-YBJ:2015cpa,LHAASO:2023gne,Cao2025}. 
These observations provide increasingly stringent tests of models of 
Galactic CR propagation and emission. 
Especially the LHAASO collaboration has reported discrepancies of Galactic diffuse $\gamma$-rays
between the measured intensities and theoretical predictions in the 
VHE regime \cite{LHAASO:2023gne,Cao2025}. The LHAASO measurement underscores the need to refine the theoretical models and to quantify 
the uncertainties in their predicted hadronic and leptonic components~\cite{Zhang2023}.

Conventional Galactic CR propagation models often assume
a steady state, replacing discrete accelerators with a continuous
source distribution~\cite{Strong1998,Strong2007}. This approximation
provides a useful description of the mean CR population, but suppresses
the temporal and spatial structure of individual sources. In reality,
CR accelerators are discrete, transient, and inhomogeneously distributed
throughout the Milky Way. Their stochastic histories can therefore cause variations in the local CR flux and, consequently, in the diffuse gamma-ray predictions inferred from it.

Previous studies have primarily examined fluctuations induced by
stochastic CR source populations. Particular attention has been paid
to electrons and positrons, whose rapid synchrotron and inverse-Compton
(IC) losses severely limit their propagation horizons at high energies.
Consequently, the local lepton flux can be dominated by a few recent nearby sources, so the locally measured spectrum may not be representative of the Galactic lepton population, particularly at high energies~\cite{Aharonian1995,Mertsch2011,Mertsch2018}. Using
time-dependent GALPROP simulations with discrete, finite-lifetime
sources, \citet{Porter2019} investigated the resulting structures
in CR distributions and interstellar emission.
\citet{Marinos2025} extended this framework to multi-TeV energies
and quantified the variability of the local electron spectrum and
diffuse IC emission for different source populations. 

The corresponding effect on hadronic emission has generally been
regarded as smaller. Unlike electrons, protons experience weak energy losses during Galactic propagation. Fluctuations in hadronic emission for a fixed source injection spectrum have therefore often been assumed to be subdominant to observational uncertainties~\cite{Porter2019,Marinos2025}. This argument, however, does not account for uncertainty in the shape and normalization of the Galaxy-wide injection spectrum.
\citet{Lv2026} showed that calibrating the Galactic proton injection with the locally measured spectrum introduces an additional uncertainty
that depends on the recent source history near Earth. A
local flux enhancement implies a lower inferred Galactic injection
level, whereas a local deficit implies a higher one. Because this
calibration coherently rescales the source population throughout the
Galaxy, its effect on hadronic diffuse gamma-ray emission survives
line-of-sight averaging and can contribute significantly to the total
theoretical uncertainty.

The corresponding local-calibration problem for electrons remains
less explored. Their short, energy-dependent cooling horizons make
the local spectrum especially sensitive to nearby-source history.
Moreover, this ambiguity extends to both the shape and normalization of the injection spectrum: different injection spectra and local source histories may produce similar electron spectra near Earth while implying different electron injection elsewhere in the Galaxy, leading to different IC emission predictions. In this work, we use three-dimensional, time-dependent GALPROP simulations with discrete, finite-lifetime sources to examine uncertainties associated with alternative injection scenarios motivated by local calibration.
Then, we present the uncertainties in the diffuse gamma-ray spectrum expected from these locally calibrated combinations of source populations and injection spectra.

The main difference between our work and \citet{Marinos2025} lies in our local-calibration method. Once the local electron spectrum is constrained by the measurements, different assumptions about the injection histories of electron sources correspond to different electron injection spectra; \citet{Marinos2025} adopt a fixed electron injection spectrum.


The remainder of this paper is organized as follows.
Section~\ref{sec:method} describes the propagation model,
source populations, local-calibration prescription, and calculation
of the gamma-ray. Section~\ref{sec:results}
presents the local electron spectra and the resulting diffuse
gamma-ray predictions. Section~\ref{sec:discussion} discusses
their interpretation, limitations, and dependence on the adopted
source assumptions. Section~\ref{sec:conclusions} summarizes
our conclusions.

\section{Propagation model and local calibration}
\label{sec:method}

\subsection{Galactic model and discrete sources}
\label{subsec:galactic}

 We use GALPROP version 57~\cite{Porter2022} to describe CR propagation
and nonthermal interstellar emission. The particle density per unit
momentum, $\psi(\bm{x},p,t)=dn/dp$, satisfies the transport
equation~\cite{Strong2007}
\begin{align}
\frac{\partial\psi}{\partial t}={}&Q(\bm{x},p,t)
 +\bm{\nabla}\cdot(D_{xx}\bm{\nabla}\psi-\bm{V}_c\psi)
 \nonumber\\
 &+\frac{\partial}{\partial p}\left[
 p^2D_{pp}\frac{\partial}{\partial p}
 \left(\frac{\psi}{p^2}\right)\right]
 \nonumber\\
 &-\frac{\partial}{\partial p}\left[
 \dot p\,\psi-\frac{p}{3}(\bm{\nabla}\cdot\bm{V}_c)\psi\right]
 -\frac{\psi}{\tau_f}-\frac{\psi}{\tau_r}.
 \label{eq:transport}
\end{align}
Here $Q$ is the injection term, $D_{xx}$ and $D_{pp}$ are the spatial
and momentum diffusion coefficients, $\bm{V}_c$ is the convection
velocity, and $\dot p=dp/dt$ describes momentum losses. The final two
terms account for fragmentation and radioactive decay where applicable.
For the high-energy electrons considered here, spatial diffusion and
radiative losses are the principal processes governing the local source
contribution. Since secondary electrons are subdominant to primary electrons in the high-energy range considered here, we include only primary electrons in the calculations.

The electron sources follow the SA50 spatial model
\cite{Porter2017,Marinos2025}: spiral arms and an axisymmetric disk
provide equal contributions to the adopted source distribution. We adopt the R12 interstellar radiation field
\cite{Robitaille2012,Porter2017}, the Pshirkov\_BSS magnetic field
\cite{Pshirkov2011}, and the three-dimensional interstellar gas
distribution of Ref.~\cite{Johannesson2018}. The propagation coefficients, radiation field, and magnetic field are held fixed~\cite{Lv2026} while source populations and electron spectra are varied. The sky maps use seventh-order HEALPix and the configured pair-absorption correction.

The Galactic population of cosmic-ray electron accelerators remains poorly constrained, particularly regarding the relative contributions of different source classes, their occurrence rates, and their
effective injection lifetimes. Potential contributors include
supernova remnants (SNRs), pulsar wind nebulae (PWNe), and other Galactic accelerators. Estimates of the Galactic supernova rate range from approximately one event every 35--125 yr \cite{Diehl:2006cf}, while statistical modeling of the
high-energy electron spectrum suggests a substantially
longer interval of about 500 yr \cite{Mertsch2018}.
The duration of efficient particle acceleration is also uncertain and may depend strongly on particle energy and source evolution.

Rather than assigning individual sources to specific accelerator classes, we adopt effective populations characterized by two parameters: the active injection lifetime $T$ of each source and the mean Galactic source creation interval $R$, corresponding to a creation rate of $R^{-1}$. We consider three representative populations, listed in Table~\ref{tab:populations}, spanning
different source lifetimes and occurrence intervals.
The corresponding mean number of active sources in the Galaxy
is $\overline{N}_{\rm act}=T/R$.
These populations are intended to explore the effects of
source stochasticity rather than to represent uniquely
identified astrophysical source classes.
Within each injection scenario, all sources share the same
injection spectrum, which is assumed to remain constant
throughout their active lifetimes.

\begin{table}[tbp]
\caption{Discrete source populations. $T$ is the active injection lifetime and $R$ is the mean Galactic source creation interval. The mean number of active sources
$\overline N_{\rm act}=T/R$ characterizes the Galactic population.}
\label{tab:populations}
\begin{ruledtabular}
\begin{tabular}{lccc}
Population & $T$ (kyr) & $R$ (yr) & $\overline N_{\rm act}$ \\
\hline
T5R500 & 5 & 500 & 10 \\
T10R100 & 10 & 100 & 100 \\
T100R50 & 100 & 50 & 2000 \\
\end{tabular}
\end{ruledtabular}
\end{table}

The number of sources contributing to the local electron flux depends
on radiative cooling, source distance, and injection history.
The propagation horizon at energy $E$ characterizes the distance
from Earth within which sources can efficiently supply electrons at
that energy before substantial cooling. With $b(E)\equiv-dE/dt>0$,
a useful estimate is
\begin{equation}
t_{\rm loss}(E)\sim\frac{E}{b(E)},\qquad
r_{\rm loss}(E)\sim\sqrt{4D(E)t_{\rm loss}(E)}.
\label{eq:horizon}
\end{equation}
Here $t_{\rm loss}$ is the radiative cooling time, and $r_{\rm loss}$
is the characteristic diffusion distance over that time.
For synchrotron losses and IC scattering in the Thomson regime,
$b(E)\propto E^2$. Adopting
$D(E)=3\times10^{28}(E/1~{\rm GeV})^{1/3}~{\rm cm^2\,s^{-1}}$
and $b(E)=b_0E^2$ with
$b_0=10^{-16}~{\rm GeV^{-1}\,s^{-1}}$ gives
$r_{\rm loss}\simeq5$~kpc, 1~kpc, and 0.2~kpc at
10~GeV, 1~TeV, and 100~TeV, respectively.
These estimates illustrate the shrinking propagation horizon with
increasing energy. Note that Eq.~(\ref{eq:horizon})
is used only to explain the trends. We adopt GALPROP to evaluate losses in the adopted Galactic
fields, including the Klein--Nishina effects.

We follow the time-dependent GALPROP framework of
Refs.~\cite{Porter2019,Marinos2025}, initializing each simulation
with a matching steady-state electron distribution
\cite{Lv2026}. We then evolve the discrete-source population for
approximately 10~Myr with an integration time step of
$\Delta t=100$~yr. Temporal fluctuations arise from intermittent
injection, diffusion, and radiative cooling. Local electron spectra are extracted at the Earth location every 5~kyr.

\subsection{Electron injection and local calibration}
\label{subsec:calibration}

The alternative injection scenarios are motivated by source-history-induced fluctuations in the local electron spectrum. To reproduce the measured spectrum, an upward fluctuation relative to the steady-state benchmark can be offset by reducing the high-energy injection, whereas a downward fluctuation can be offset by increasing it.

We model electron injection as a continuous broken power law in the kinetic energy $E$, with a high-energy cutoff:

\begin{widetext}
\begin{equation}
q_e(E)=A_e
\exp\!\left[-\left(\frac{E}{E_c}\right)^\beta\right]
\begin{cases}
\displaystyle
\left(\frac{E}{E_{b,0}}\right)^{-\nu_0},
& E<E_{b,0}, \\[6pt]
\displaystyle
\left(\frac{E}{E_{b,0}}\right)^{-\nu_1},
& E_{b,0}\le E<E_{b,1}, \\[6pt]
\displaystyle
\left(\frac{E_{b,1}}{E_{b,0}}\right)^{-\nu_1}
\left(\frac{E}{E_{b,1}}\right)^{-\nu_2},
& E_{b,1}\le E<E_{b,2}, \\[6pt]
\displaystyle
\left(\frac{E_{b,1}}{E_{b,0}}\right)^{-\nu_1}
\left(\frac{E_{b,2}}{E_{b,1}}\right)^{-\nu_2}
\left(\frac{E}{E_{b,2}}\right)^{-\nu_3},
& E\ge E_{b,2}.
\end{cases}
\label{eq:injection}
\end{equation}
\end{widetext}
Here $A_e$ is the amplitude, $E_c=1$~PeV, and $\beta=2$ controls the cutoff sharpness. All scenarios share \(\nu_0=1.5\), \(\nu_1=2.8\), \(E_{b,0}=5.3\)~GeV, and \(E_{b,1}=79.7\)~GeV. The steady-state benchmark adopts \(\nu_2=2.5\), \(\nu_3=2.9\), and \(E_{b,2}=1.0\)~TeV, as determined by a fit to the spectra measured by AMS-02~\cite{Aguilar2021} and DAMPE~\cite{DAMPE2017}.
To determine the alternative injection spectra, we adjust the high-energy injection parameters so that selected percentiles of the resulting local flux distributions approach the steady-state benchmark as closely as possible. For some injection-history scenarios, the local calibration requires an additional softening of the injection spectrum at high energies, corresponding to the fourth branch of Eq.~(\ref{eq:injection}). 

\subsection{Diffuse Gamma-ray emission}
\label{subsec:emission}

For each electron injection scenario, we calculate the IC emissivity
in the adopted radiation field as
\begin{align}
q_{\rm IC}(E_\gamma,\bm x,t)={}&
c\int dE_e\,n_e(E_e,\bm x,t)
\nonumber\\
&\times\int d\epsilon\,n_{\rm ph}(\epsilon,\bm x)
\frac{d\sigma_{\rm IC}}{dE_\gamma}.
\label{eq:ic}
\end{align}
Here $n_e$ and $n_{\rm ph}$ are differential electron and photon
densities, and the scattering kernel includes the Klein--Nishina dependence. We use the resulting isotropic IC emission maps in the subsequent analysis. 

We integrate the emissivity along each line of sight, including
photon--photon absorption, and average the unmasked pixels in the
inner plane, $15^\circ<l<125^\circ$ and $|b|<5^\circ$, and the
outer plane, $125^\circ<l<235^\circ$ and $|b|<5^\circ$.
The modeled components and observational comparison use the same
LHAASO source mask~\cite{Cao2025}. The Fermi-LAT data from
Ref.~\cite{Zhang2023} use the same mask treatment.

To isolate the uncertainties arising from the IC component in the diffuse gamma-ray emission, we hold the proton-induced pion-decay component fixed at the steady-state prediction of Ref.~\cite{Lv2026}. Its spectrum is kept fixed across all electron populations, and no additional enhancement from helium or heavier nuclei is applied in either sky region. Bremsstrahlung is neglected above approximately 100~GeV, consistent with the high-energy focus of Ref.~\cite{Marinos2025}.

\section{Results}
\label{sec:results}

\subsection{Local electron fluctuations}
\label{subsec:localresults}

\begin{figure}[!htbp]
\includegraphics[width=\columnwidth]{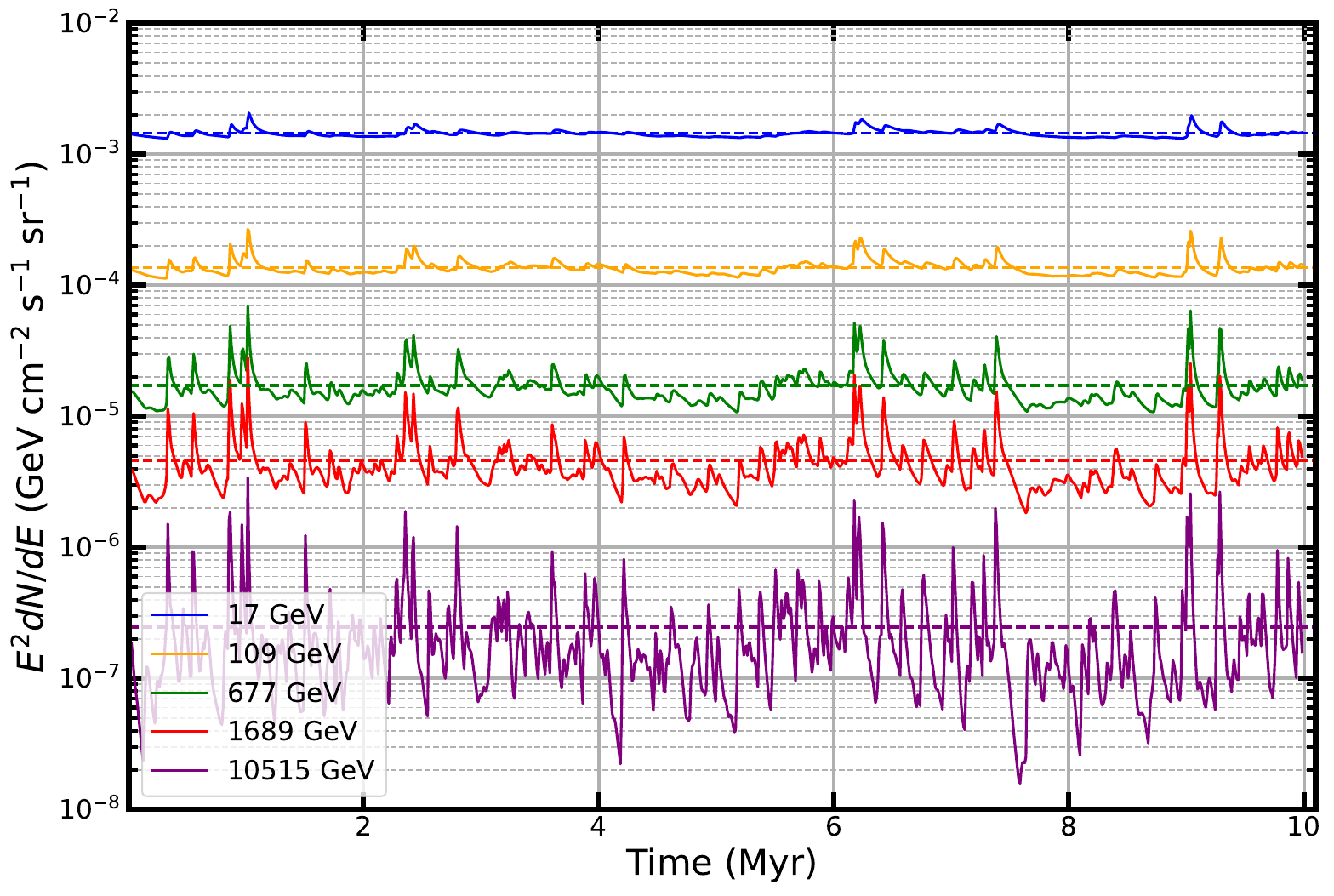}
\caption{Local primary-electron flux history for the SA50 T10R100 mid
scenario, at approximately 17, 109, 677, 1689, and 10515~GeV.
Solid curves show the time-dependent flux over about
10~Myr. Dashed curves of the same colors
show the matching steady-state reference.}
\label{fig:history}
\end{figure}

Figure~\ref{fig:history} shows the temporal evolution of the local primary-electron flux at five energies for the T10R100 mid scenario. Here, “mid” denotes the scenario in which the medians of the resulting local flux distributions approach the steady-state benchmark. The corresponding electron injection parameters are listed in Table~\ref{tab:injection}. The low-energy flux is relatively stable, whereas the high-energy flux exhibits pronounced fluctuations.

This transition reflects the decreasing cooling time and propagation
horizon with increasing energy, as indicated by Eq.~(\ref{eq:horizon}). At low
energies, electrons from a large number of sources and injection episodes overlap,
forming a persistent background that suppresses relative fluctuations.
At high energies, radiative losses restrict the contributing sources
to those sufficiently nearby and recent. A strong contribution from
such a source can produce a large upward excursion, while its absence
can leave a local deficit. The local flux thus changes from a nearly
continuous electron sea at low energies to a more intermittent signal
at high energies.

\begin{figure}[!htbp]
\includegraphics[width=\columnwidth]{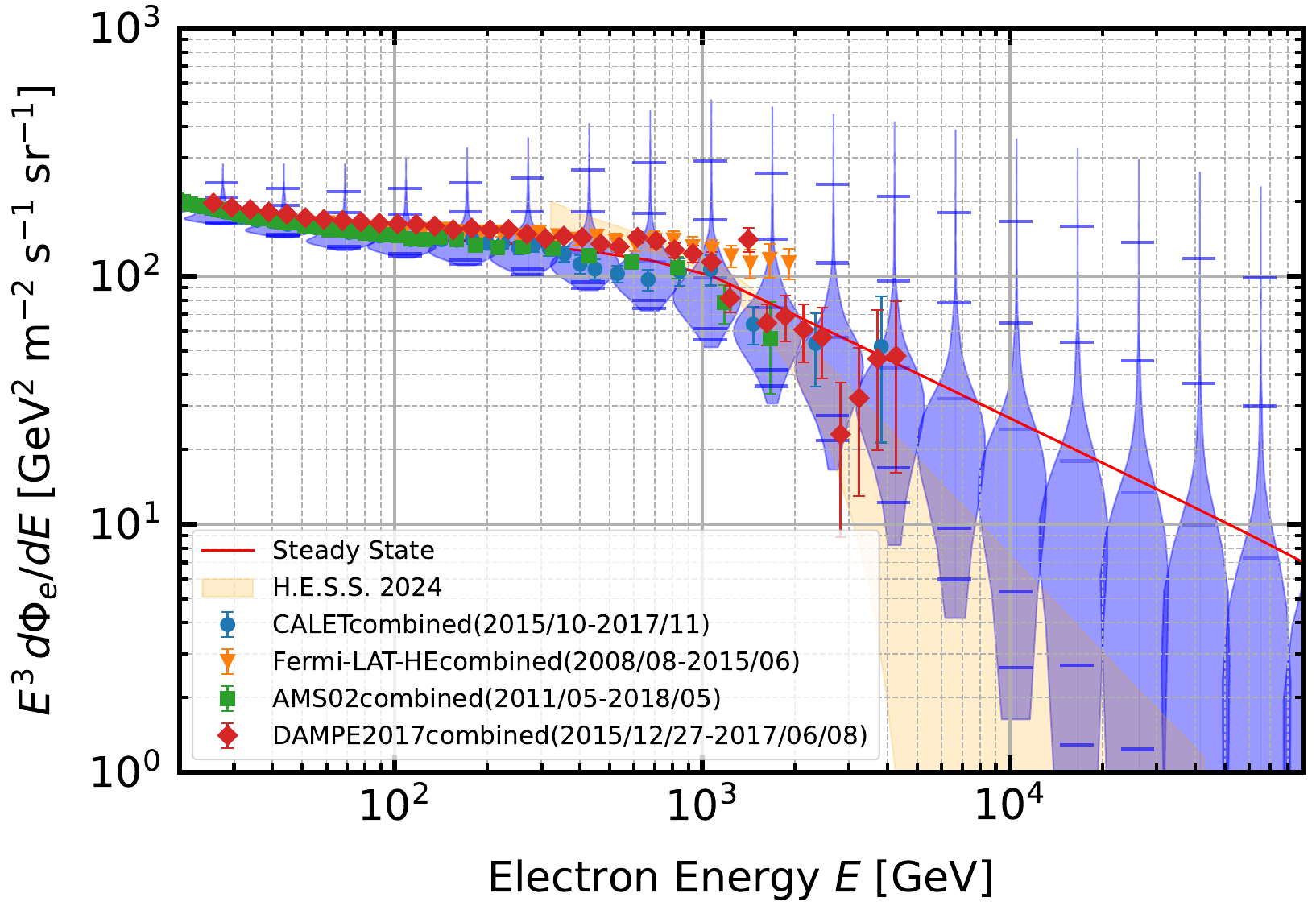}
\caption{Fluctuation of local primary-electron spectrum for the SA50 T10R100
mid injection, induced by uncertainties of electron injection history. Blue violins show the sampled flux distributions at
selected energies; the red line is the steady-state
benchmark. Horizontal markers denote the median and the 1st, 5th,
95th, and 99th percentiles. Data points and the orange H.E.S.S. band are all-electron
measurements \cite{Aguilar2021,DAMPE2017,CALET2018,
FermiElectron2017,HESS2024}.}
\label{fig:mid}
\end{figure}

Figure~\ref{fig:mid} illustrates these variations through the temporal flux distributions at selected energies. The distributions broaden toward the TeV range and develop extended high-flux tails. These widths quantify the temporal spread generated by the source history within a single fixed injection model. The steady-state spectrum provides a common benchmark for comparison with the local measurements.

\subsection{Injection uncertainty from local calibration}
\label{subsec:injectionresults}

Source fluctuations introduce ambiguity when local electron
measurements are used to infer Galactic injection, because the
present-day spectrum reflects a particular local source history.
A local enhancement allows a lower Galactic injection to approach
the benchmark, whereas a local deficit allows a higher injection
to do so.

\begin{figure}[!htbp]
\includegraphics[width=\columnwidth]{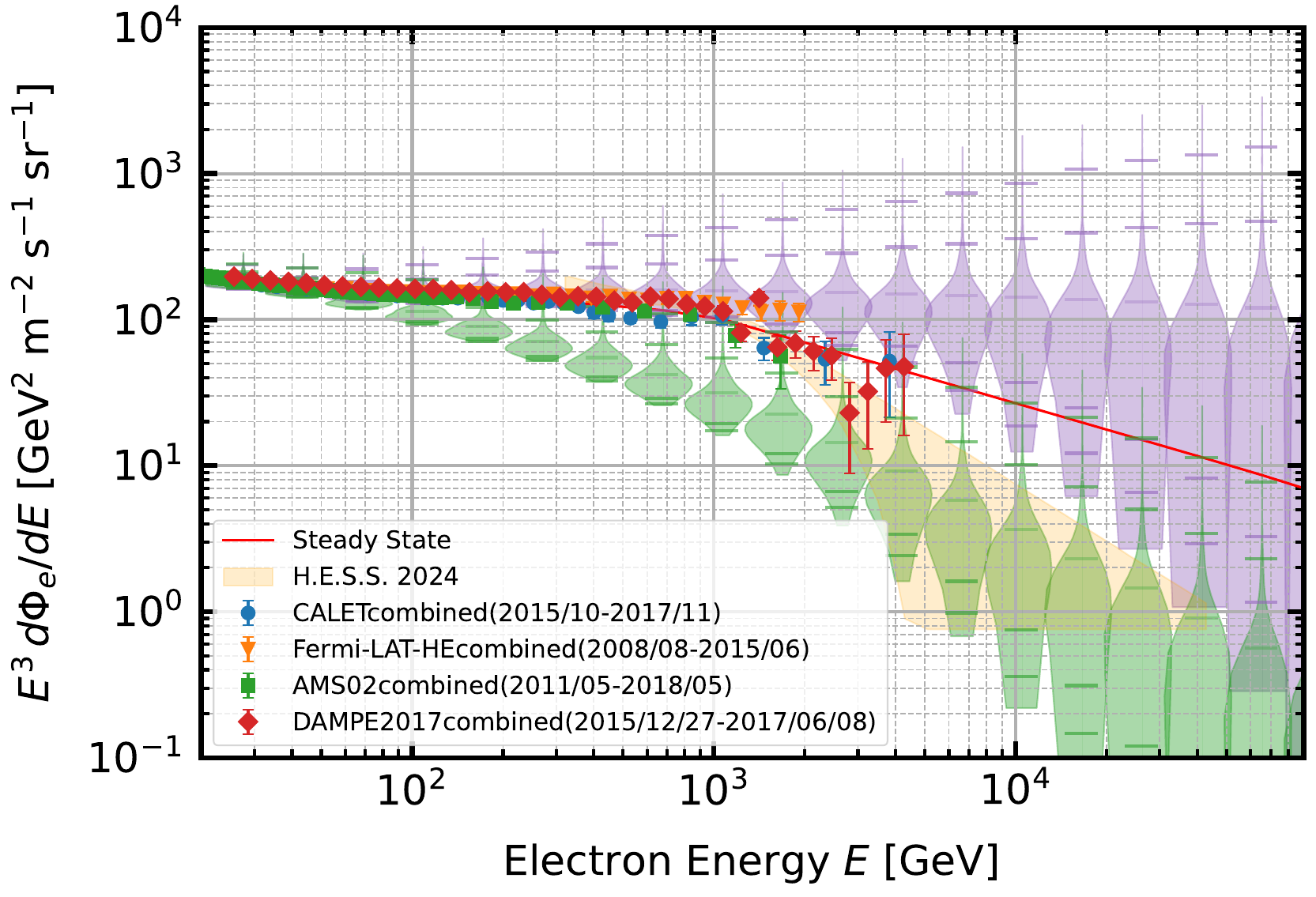}
\caption{Local electron flux distributions for the SA50 T10R100 upper
injection (purple) and lower injection (green), compared with the same
red benchmark and data as in Fig.~\ref{fig:mid}. Marker conventions
are unchanged. Upper and lower denote Galactic injection prescriptions,
which can approach the local benchmark through downward and upward
source-history fluctuations, respectively.}
\label{fig:bounds}
\end{figure}

For each source population, we therefore adjust the injection parameters so that the 99th percentiles of the lower-injection local flux distributions and the 1st percentiles of the
upper-injection distributions approach the steady-state benchmark as closely as possible. These prescriptions represent alternative Galactic injections compatible with different local source histories. Figure~\ref{fig:bounds} illustrates this construction for the case of T10R100 as an example,
using the upper and lower injection prescriptions listed in
Table~\ref{tab:injection}. The corresponding local flux distributions,
shown in purple and green, respectively, are compared with the steady-state benchmark and local measurements. We apply the same procedure to the other source populations. The injection parameters for all scenarios are summarized in Table~\ref{tab:injection}.

\begin{table*}[t]
\caption{Electron injection scenarios above $E_{b,1}=79.7$~GeV. The mid, lower, and upper scenarios are selected so that the
median, 99th percentile, and 1st percentile of the resulting
local flux distributions, respectively, approach the
steady-state benchmark as closely as possible.
A dash indicates that no additional high-energy break is introduced.
All cases have a 1~PeV cutoff.}
\label{tab:injection}
\begin{ruledtabular}
\begin{tabular}{llccc}
Population & Scenario & $\nu_2$ & $E_{b,2}$ (TeV) & $\nu_3$  \\
T10R100 & Mid   & 2.5 & 1.0 & 2.9 \\
T10R100 & Upper & 2.3 & ---     & ---     \\
T10R100 & Lower & 2.9 & 1.6 & 3.3 \\
T5R500  & Upper & 2.2 & ---     & ---     \\
T5R500  & Lower & 3.0 & 1.8 & 3.3 \\
T100R50 & Upper & 2.3 & 0.4 & 2.5 \\
T100R50 & Lower & 2.9 & 2.0 & 3.2 \\
\end{tabular}
\end{ruledtabular}
\end{table*}

\subsection{Diffuse gamma-ray emission}
\label{subsec:gammaresults}

Because each injection prescription applies to the entire source population, the upper and lower calibrations yield different large-scale electron distributions despite their overlapping local flux distributions. This calibration ambiguity therefore translates into uncertainty in the Galactic IC emission and, consequently, the total diffuse gamma-ray intensity discussed below.

\begin{figure}[!htbp]
\includegraphics[width=\columnwidth]{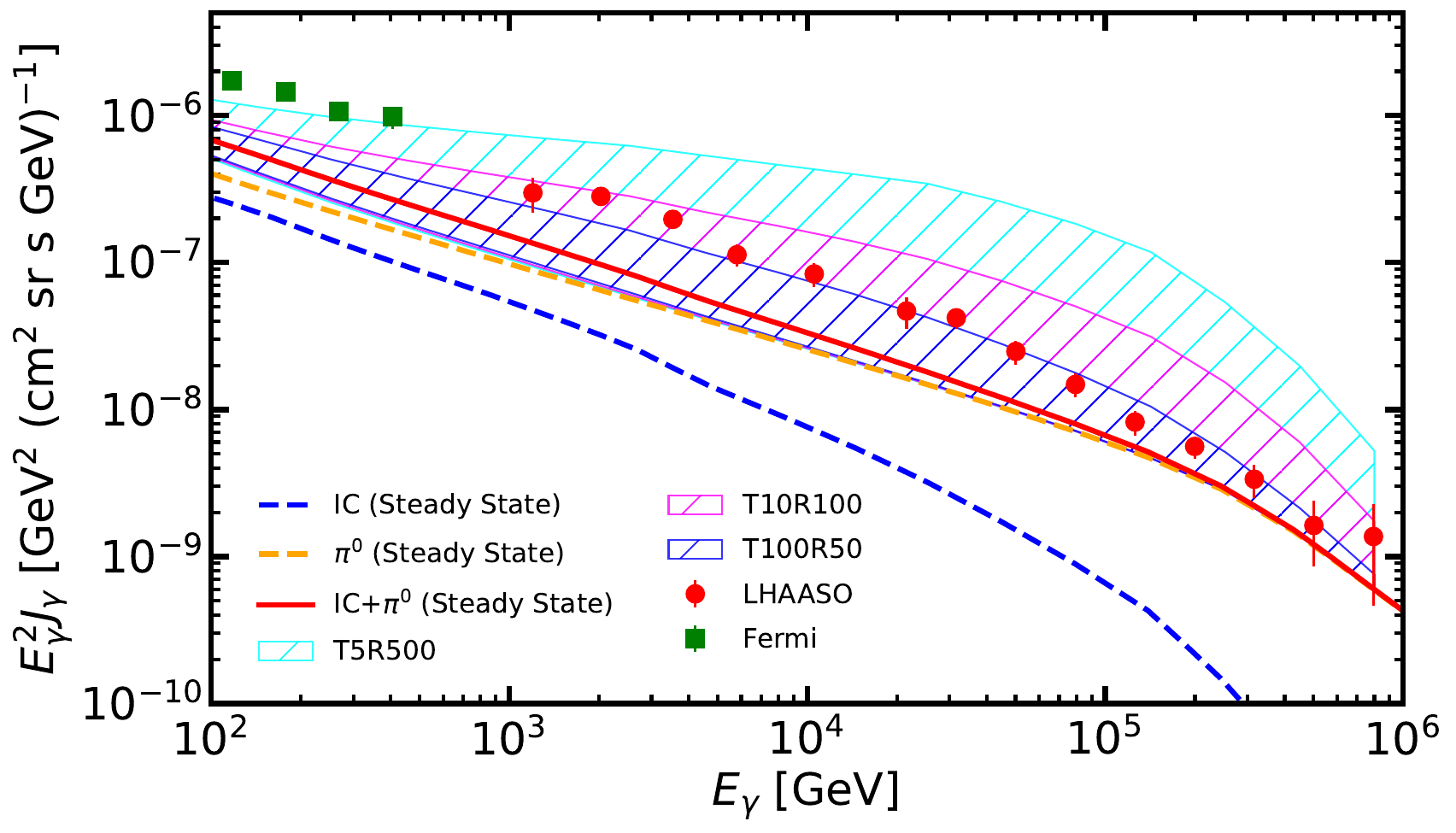}
\caption{Gamma-ray intensities in the masked inner Galactic plane,
$15^\circ\le l\le125^\circ$ and $|b|\le5^\circ$. The blue dashed
curve is the steady-state IC result; orange dashed
shows the fixed proton-induced pion-decay template adopted from
Ref.~\cite{Lv2026}, and red is their sum. Hatched bands show the predictions for T5R500 (cyan), T10R100 (magenta), and T100R50 (blue). For each population, the lower and upper boundaries are defined by the 2.5th percentile of the lower-injection IC distribution and the 97.5th percentile of the upper-injection IC distribution, respectively, with the same fixed pion-decay contribution added to both. Fermi-LAT and
LHAASO measurements are included for comparison
\cite{Zhang2023,Cao2025}.}
\label{fig:inner}
\end{figure}

\begin{figure}[!htbp]
\includegraphics[width=\columnwidth]{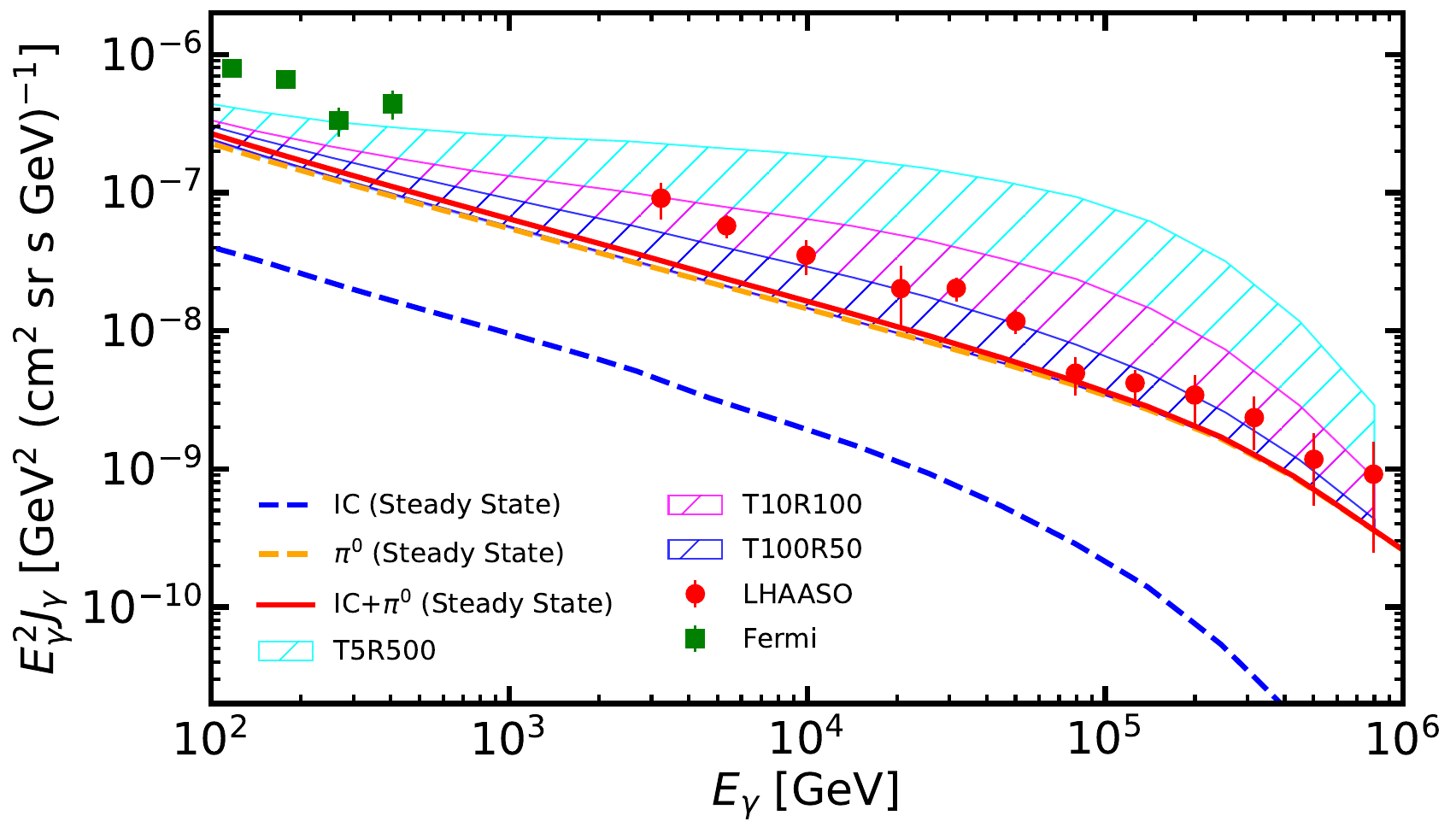}
\caption{As in Fig.~\ref{fig:inner}, for the masked outer Galactic
plane, $125^\circ\le l\le235^\circ$ and $|b|\le5^\circ$. The band widths reflect both temporal source-history variability and differences between the selected electron injection scenarios.}
\label{fig:outer}
\end{figure}

For each source population, we calculate the time-dependent IC emission
separately for the upper and lower electron injection prescriptions
and construct intensity distributions from the temporal samples.
At each gamma-ray energy, the IC range extends from the 2.5th
percentile of the lower-injection distribution to the 97.5th
percentile of the upper-injection distribution, incorporating both
source-history variability and the adopted injection alternatives. Adding the same fixed proton-induced pion-decay component to these
ranges gives the total IC+$\pi^0$-decay predictions shown in
Figs.~\ref{fig:inner} and \ref{fig:outer} for the masked inner and
outer Galactic planes. The blue dashed curves show the steady-state
IC predictions, the orange dashed curves show the fixed pion-decay
template adopted from Ref.~\cite{Lv2026}, and the red curves show
their sum. Because the pion-decay component is held fixed, the
hatched ranges reflect only the electron-related uncertainty
described above.

Both Galactic-plane regions show the broadest intensity range for
T5R500, an intermediate range for T10R100, and the narrowest for
T100R50. Less frequent source formation and shorter injection
lifetimes favor a more intermittent electron supply, whereas more
frequent, longer-lived sources allow greater overlap of individual
contributions. 

The total-intensity ranges extend farther above the steady-state
reference than below it. The fixed pion-decay component sets a floor
that limits the reduction in total intensity when IC emission is
suppressed, while enhanced IC emission can raise the total
substantially. This upward extension remains pronounced even in
the outer plane, where the reference IC contribution is relatively
small. The IC-only predictions are presented in
Appendix~\ref{app:pureic}.

The steady-state predictions lie below much of the LHAASO data,
whereas the ranges obtained with the alternative electron injection
prescriptions extend toward and, in some cases, above the measured
intensities. For the sparse source populations, these ranges exceed
the quoted measurement uncertainties over substantial portions of
the TeV band, highlighting the importance of source stochasticity
and the associated injection ambiguity in diffuse gamma-ray modeling. At lower energies, electron fluctuations are relatively smaller, and the predicted ranges do not encompass all Fermi-LAT data points.

We highlight that the comparisons presented here are intended to illustrate electron-related uncertainty of the diffuse gamma-ray spectrum, rather than establish agreement with the measurements. A complete interpretation would also require contributions from helium and heavier nuclei, as well as bremsstrahlung, which are not included in these predictions.

\section{Discussion}
\label{sec:discussion}

\subsection{Local calibration and source-population implications}
\label{subsec:interpretation}
The local electron spectrum need not reflect the Galactic injection
shape: TeV softening can arise from a lack of recent nearby sources
without an injection break~\cite{Mertsch2018,Marinos2025}.
Extending the local-calibration argument of Ref.~\cite{Lv2026},
energy-dependent cooling makes the inferred injection spectrum sensitive to source history. In contrast to fluctuations at fixed injection~\cite{Porter2019,Marinos2025}, differences in IC emission arise from alternative Galactic injection scenarios combined with different stochastic source histories. This ambiguity depends on both the source lifetime and the creation interval. Shorter source lifetimes and longer creation intervals tend to make electron injection more intermittent, whereas longer lifetimes and shorter intervals increase the temporal overlap of injection from different sources.

Although source stochasticity introduces substantial uncertainty when
Galactic electron injection is calibrated to local measurements,
several complementary observations may help reduce this ambiguity.
Combining local lepton spectra with the energy-dependent longitude and latitude profiles of diffuse gamma-ray emission could constrain electrons beyond the local cooling horizon. Such analyses
could distinguish injection alternatives that approach the same local
benchmark but predict different Galactic IC intensities and spectra.
Radio and microwave synchrotron data could provide complementary
constraints on lower-energy electrons and help assess the large-scale
source distribution, provided that magnetic-field uncertainties are
accounted for~\cite{Strong2011}. 

\subsection{High-energy extrapolation and interpretation of diffuse emission}
\label{subsec:limitations}
The uncertainty ranges presented here depend on extrapolating the
electron spectrum beyond the energies probed by local measurements.
In particular, the predictions toward PeV energies are conditional
on the adopted broken-power-law prescriptions and 1~PeV cutoff.
Allowing additional freedom in this extrapolation could broaden
the predicted ranges, so the uncertainty of the diffuse emission estimated in this work is conservative, especially at the highest energies.
These ranges illustrate the uncertainty associated with electron source
stochasticity and local calibration under the assumed spectral formulas.

A related physical picture emerges from studies proposing that the
collective emission from unresolved pulsar halos can explain the
diffuse gamma-ray excess over conventional CR--ISM
predictions~\cite{Linden:2017blp,Dekker:2023six,Yan:2023hpt}, similar to the excess illustrated
in Figs.~\ref{fig:inner} and \ref{fig:outer}. If Earth lies beyond the effective propagation
range of their high-energy electrons and positrons, these particles
can cool before reaching us while still producing IC emission that
contributes to the measured Galactic diffuse intensity. The locally
measured electron spectrum may therefore underrepresent the Galactic
lepton population responsible for this emission. Such scenarios
illustrate our central argument: a low local electron flux does not
necessarily imply weak Galactic IC emission. 

\section{Conclusions}
\label{sec:conclusions}

Using three-dimensional, time-dependent GALPROP simulations, we have examined how local electron calibration introduces uncertainty into the prediction of Galactic IC emission. Strong, energy-dependent cooling makes the local spectrum sensitive to nearby source history, so its shape cannot be mapped directly onto the electron injection spectrum. Different Galactic injection scenarios, combined with different stochastic source histories within the local cooling horizon, can yield similar local electron spectra while producing differences in Galactic IC emission that persist after line-of-sight averaging.

For both the inner and outer Galactic-plane regions, the amplitude of the expected fluctuations in the diffuse IC emission is significant and can be larger than the so-called diffuse gamma-ray excess reported by observations. This highlights the importance of accounting for the stochasticity of electron sources when interpreting the Galactic diffuse gamma-ray emission. A lower birth rate or shorter lifetime of the electron sources leads to larger uncertainties in the electron injection spectrum inferred through the local calibration, which propagate directly to the predicted IC spectrum.

Our results indicate that local electron measurements alone cannot reasonably determine
the Galactic high-energy electron population and the typical injection spectrum. 
Detailed measurements of the longitude and latitude distribution of the diffuse gamma-ray emission, together with synchrotron emission measurements, will help reduce the ambiguity in the Galactic electron source population and thereby provide better constraints on the IC component of the diffuse gamma-ray emission.

\begin{acknowledgements}
This work is supported by the National Natural Science Foundation of China under grants Nos.~12393853, 12175248 and by the 2026 Open Research Fund of the State Key Laboratory of Particle Astrophysics.
\end{acknowledgements}

\bibliography{references}
\clearpage

\appendix

\section{Diffuse gamma-ray emission from inverse-Compton scattering}
\label{app:pureic}

\begin{figure}[!htbp]
\includegraphics[width=\columnwidth]{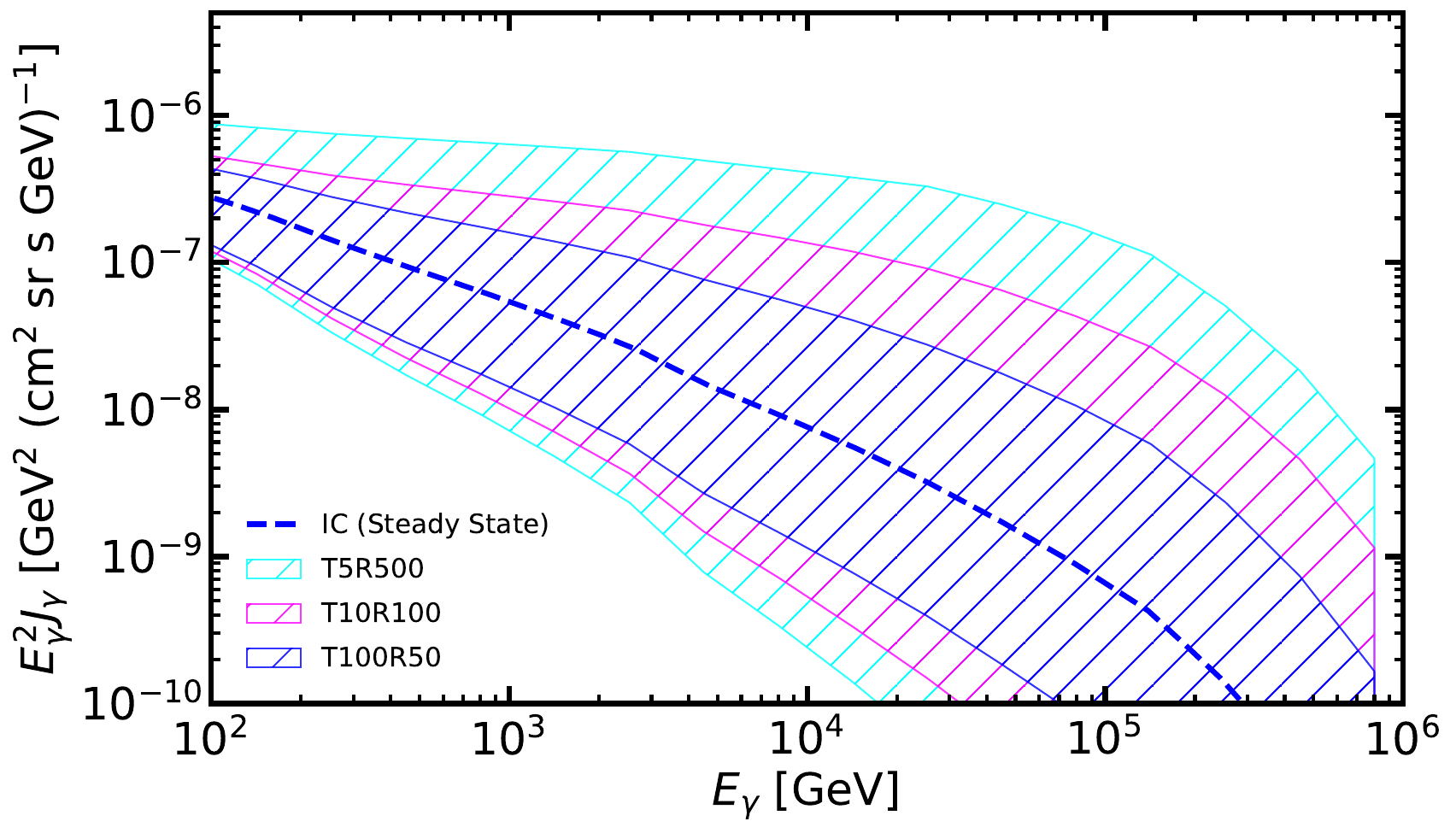}
\caption{IC gamma-ray intensities in the masked inner Galactic
plane, $15^\circ\le l\le125^\circ$ and $|b|\le5^\circ$.
The blue dashed curve shows the steady-state
prediction. Hatched ranges correspond to T5R500 (cyan), T10R100
(magenta), and T100R50 (blue), with boundaries defined by the 2.5th percentile of the lower-injection IC distribution and the 97.5th percentile of the upper-injection IC distribution, respectively.}
\label{fig:innerpureic}
\end{figure} 

\begin{figure}[!htbp]
\includegraphics[width=\columnwidth]{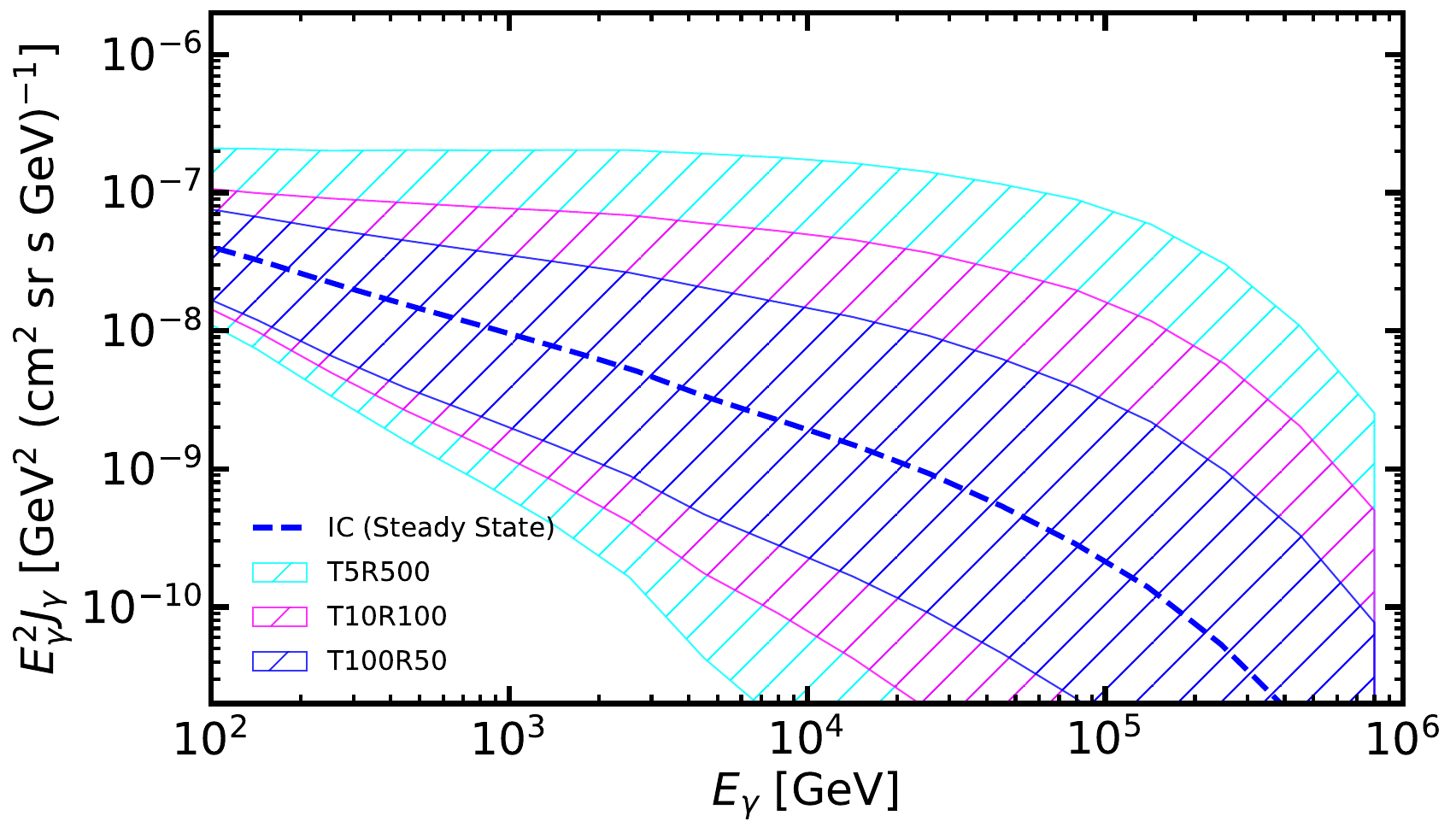}
\caption{As in Fig.~\ref{fig:innerpureic}, for the masked outer
Galactic plane, $125^\circ\le l\le235^\circ$ and $|b|\le5^\circ$.
Only IC emission is shown, with the same reference and range
definitions.}
\label{fig:outerpureic}
\end{figure}

Figures~\ref{fig:innerpureic} and \ref{fig:outerpureic} show the
IC components of the predictions in Figs.~\ref{fig:inner} and
\ref{fig:outer}, without pion-decay or other emission contributions.
The blue dashed curves show the steady-state IC predictions.
For each source population, the hatched range extends from the
2.5th percentile of the lower-injection IC distribution to the
97.5th percentile of the upper-injection distribution at each energy,
combining temporal source-history variability with the selected
injection alternatives.

In both Galactic-plane regions, the range is broadest for T5R500,
intermediate for T10R100, and narrowest for T100R50. The fractional
spread relative to the steady-state IC prediction increases markedly
with energy, reflecting the greater sensitivity of high-energy
electrons to source history and the resulting ambiguity in locally
inferred injection spectra. Although the outer-plane IC intensity
is lower, its relative uncertainty remains substantial. These
population-dependent ranges reflect both the source lifetimes and
creation intervals and the injection alternatives adopted for each
population.

\end{document}